\documentclass[a4paper]{article}
\usepackage{ISCSLP2026}
\usepackage{booktabs}
\usepackage{multirow}
\usepackage{graphicx}
\usepackage{pifont}
\usepackage{amssymb}

\usepackage{hyperref}
\usepackage[nameinlink,noabbrev]{cleveref}

\title{Targeted Data Augmentation and Class-Aware Training for Bilingual Nonverbal Vocalization Recognition}

\name{
    Yun Chen$^{1,2}$\thanks{This work was carried out while Yun Chen was an intern with the Tencent HY Speech Team.},
    Taihui Wang$^1$,
    Ziyu Zhang$^1$,
    Jinzheng Zhao$^1$,
    Arshdeep Singh$^2$,
    Rilin Chen$^1$,
    Philip J. B. Jackson$^3$,
    Mark D. Plumbley$^2$
}

\address{
    $^1$ Tencent HY Speech Team, China\\
    $^2$ King's College London, United Kingdom\\
    $^3$ CVSSP, University of Surrey, United Kingdom
}

\email{
    yun.2.chen@kcl.ac.uk, mark.plumbley@kcl.ac.uk
}

\begin{document}

\maketitle
\begin{abstract}
Conventional ASR systems often omit nonverbal vocalizations (NVVs) that
carry important paralinguistic information. Track~1 of the NVVSpeech
Challenge requires bilingual tagged transcription of 16 NVV categories,
jointly evaluating lexical recognition, category prediction, and
transcript-relative tag placement. The task is complicated by
fragmented and long-tailed resources, scarce natural recordings, and
language-dependent error patterns. To address these challenges, we adapt Qwen3-ASR-1.7B along
three dimensions. At the data level, we
combine tagged speech generation and voice conversion with aligned
insertion of isolated NVVs into natural recordings. At the training
level, class-aware sampling and language-dependent tag weighting are
used during LoRA fine-tuning. At inference time, language- and
class-specific decoding calibration adjusts residual precision--recall
imbalance. On the
official test set, our system achieves official language-specific scores of 66.76 for Chinese
and 63.56 for English, ranking first and second in the respective
language tracks. Its official bilingual score of 65.16 ranks second and exceeds the
official baseline by 31.84 absolute points.
\end{abstract}


\section{Introduction}
Nonverbal vocalizations (NVVs), such as laughter, sighs, coughs,
and breaths, convey affective, interactional, and physiological
information that is often omitted or normalized by conventional
automatic speech recognition (ASR) systems~\cite{brooks2023vocalbursts,
koudounas2025voc2vec,ye2025scalable,yang2026wesr}. Preserving
these events requires an NVV-aware recognizer to solve three
coupled problems: transcribing lexical content, identifying each
NVV category, and inserting the corresponding tag at the correct
transcript-relative position. Track 1 of the ISCSLP 2026 NVVSpeech
Challenge\footnote{\url{https://nvvspeech-challenge.github.io}}
formalizes this setting for 16 NVV categories in Mandarin
Chinese and English, jointly evaluating event detection, tag
placement, and lexical transcription accuracy.

Previous studies have represented nonverbal events as inline ASR
tokens and developed position-aware event-speech recognition
benchmarks~\cite{condron2021nvv,yang2026wesr,liao2026emilia}. Data-centric approaches have further improved
low-resource NVV recognition through curriculum learning, transfer
from acoustically related events, class rebalancing, and
voice-conversion augmentation~\cite{yang2026beyond}.
Feature-level methods such as SpecAugment improve general ASR
robustness~\cite{park2019specaugment}, but do not directly address NVV
category coverage. Nevertheless, the bilingual
16-category setting considered here exposes three unresolved
practical issues. First, existing NVV corpora differ substantially
in language, recording conditions, annotation schemes, and category
coverage~\cite{ye2025scalable,liao2026emilia,mai2026mnv,
wu2025smiip,borisov2025nonverbaltts,bai2026synparaspeech}, resulting in a highly long-tailed training
distribution. Second, rare or weakly articulated NVVs are difficult
to distinguish from background noise and acoustically similar
events; meanwhile, fully synthetic examples may not provide natural
acoustic context or reliable supervision for transcript-relative
tag placement. Third, the same category exhibits different
precision–recall patterns across languages, making uniform training
and decoding decisions suboptimal.

We address these issues by adapting Qwen3-ASR-1.7B~\cite{shi2026qwen3} with a
three-level strategy. At the data level, we combine tagged speech
generation and voice conversion with an aligned event-insertion
procedure. The latter inserts isolated NVVs into reliable
non-speech intervals of natural recordings while synchronously
updating the transcript, thereby preserving both acoustic context
and tag position. At the training level, class-aware sampling and
language-dependent tag weighting strengthen supervision for
underrepresented events during LoRA~\cite{hu2021lora} fine-tuning. At
inference time, language- and class-specific decoding calibration uses
logit biases selected from official test-set evaluation feedback to
compensate for residual precision--recall imbalance.

Our main contributions are as follows:
(1) We develop a two-branch augmentation pipeline for long-tailed
bilingual NVV recognition, including aligned event insertion that
preserves natural context and transcript-relative supervision.
(2) We combine class-aware sampling, language-dependent tag
weighting, and language- and class-specific decoding calibration in a unified,
parameter-efficient NVV-aware ASR system.
(3) In Track 1 of the ISCSLP 2026 NVVSpeech Challenge, our system achieves
official language-specific scores of 66.76 for Chinese and 63.56 for English, ranking
first and second in the respective language tracks and second
overall.

\section{System Description}

\subsection{Foundation Model}
We use Qwen3-ASR-1.7B~\cite{shi2026qwen3}, an open-source multilingual
ASR model that combines large-scale speech training with the strong
audio understanding capabilities of its foundation model,
Qwen3-Omni~\cite{xu2025qwen3}. It supports both Mandarin Chinese and English and
provides a strong pretrained initialization for adapting lexical ASR to
tagged NVV recognition.

\begin{figure*}[!t]
    \centering
    \includegraphics[width=1\textwidth]{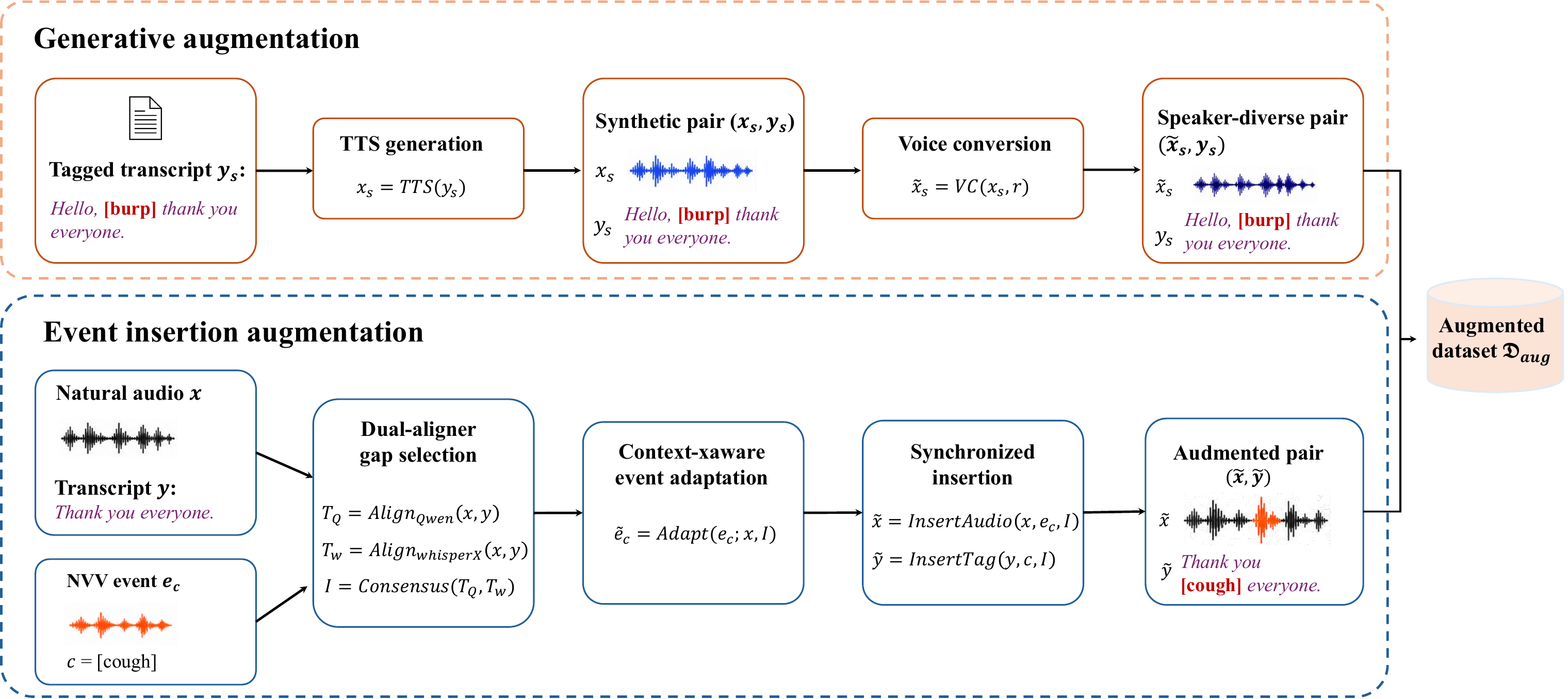}
    \caption{Overview of the proposed data augmentation pipeline. The
    generative branch synthesizes speech from tagged transcripts and
    applies voice conversion to increase speaker diversity. The event
    insertion branch selects reliable non-speech intervals using two
    forced aligners, adapts isolated NVV segments to the local acoustic
    context, and synchronously updates the waveform and transcript.}
    \vspace{-10pt}

    \label{fig:data_aug}
\end{figure*}

\subsection{Data Preparation and Augmentation}
Public nonverbal speech datasets provide highly uneven category
coverage~\cite{ye2025scalable,liao2026emilia,mai2026mnv,
wu2025smiip,borisov2025nonverbaltts,bai2026synparaspeech,
gong2022vocalsound,
yang2026wesr}. Common events such as \textit{laugh}, \textit{cough},
and \textit{sigh} occur across multiple corpora, whereas
\textit{yawn}, \textit{burp}, \textit{snore}, \textit{hum},
\textit{hiss}, and \textit{lipsmack} remain sparsely represented.
Directly pooling these resources would therefore retain a long-tailed
training distribution and bias the recognizer toward frequent classes.
To improve both category coverage and acoustic diversity, we construct
the two-branch augmentation pipeline shown in Figure~\ref{fig:data_aug},
following Yang et al.~\cite{yang2026beyond}. The
upper branch synthesizes tagged utterances and diversifies their speaker
characteristics, whereas the lower branch inserts isolated NVV events
into natural speech. Both branches output paired audio and tagged
transcripts, which are combined into the augmented training set
$\mathcal{D}_{\mathrm{aug}}$.

\noindent\textbf{Augmenting Low-Resource Vocalizations with Generative Speech Models.}
Speech synthesis and voice conversion have been shown to improve ASR
under low-resource conditions~\cite{casanova2023asr}. In the upper
branch of Figure~\ref{fig:data_aug}, a tagged transcript
$\mathbf{y}_s$ containing a target NVV is passed to a speech generation
model to obtain synthetic audio $\mathbf{x}_s$. ElevenLabs~\cite{elevenlabs2026tts}
provides samples for low-resource classes such as \textit{burp},
\textit{yawn}, \textit{snore}, and \textit{hum}, while MiniMax~\cite{minimax2025speech}
covers 14 of the 16 target classes. Because some categories are generated
by only a small number of synthetic voices, we further apply
Chatterbox-based voice conversion~\cite{chatterboxtts2025}. Given a
reference speaker $\mathbf{r}$, voice conversion produces
$\tilde{\mathbf{x}}_s$ while retaining the original tagged transcript
$\mathbf{y}_s$. This branch therefore yields speaker-diverse synthetic
pairs $(\tilde{\mathbf{x}}_s,\mathbf{y}_s)$.

\noindent\textbf{Augmentation via Nonverbal Event Insertion.}
The lower branch of Figure~\ref{fig:data_aug} reduces the domain mismatch
between fully synthesized utterances and natural recordings. We collect
isolated snoring events from Khan~\cite{khan2019snoring}, and obtain
\textit{yawn}, \textit{moan}, \textit{sneeze}, \textit{cry}, and
\textit{lipsmack} events from the Deeply Nonverbal Vocalization
Dataset~\cite{deeply_nonverbal}. Silent or low-quality segments are
removed, and long events are trimmed or randomly cropped.

For each natural audio--transcript pair $(\mathbf{x},\mathbf{y})$, we
obtain word-level timestamps from Qwen3-ForcedAligner-0.6B~\cite{qwen2026forcedaligner}
and WhisperX~\cite{bain2023whisperx}. Their outputs
$T_Q$ and $T_W$ are cross-validated to identify a reliable non-speech
interval $I$ between adjacent words. An isolated event
$(\mathbf{e}_c,c)$ is then adapted to the local context by matching its
duration, sampling rate, channel format, and loudness. Finally, we insert
the adapted event into $\mathbf{x}$ with fade-in and fade-out at the
boundaries, while inserting the corresponding class tag $c$ into
$\mathbf{y}$ at the same position. The synchronized outputs
$(\tilde{\mathbf{x}},\tilde{\mathbf{y}})$ retain the natural acoustic
context and provide accurately aligned NVV supervision.

\vspace{-5pt}

\subsection{Supervised Fine-Tuning}

\noindent\textbf{Model adaptation.}
We perform supervised fine-tuning on a pretrained Qwen3-ASR model using paired audio and transcripts containing both verbal content and nonverbal vocalization tags. Each training target follows the same format as the evaluation output, where nonverbal events are represented using tags such as \texttt{[cough]}, \texttt{[snore]}, and \texttt{[yawn]}. To reduce computational cost and preserve the pretrained speech recognition capability, we adopt low-rank adaptation (LoRA)~\cite{hu2021lora}. LoRA modules with rank $r=8$ and scaling factor $\alpha=16$ are applied to both the audio encoder and language-model layers, while the remaining pretrained parameters are frozen.

\noindent\textbf{Class-aware sampling.}
The original training data exhibit substantial imbalance across event classes and languages. Frequent classes, such as \textit{breath}, \textit{laugh}, and \textit{sigh}, contain substantially more samples than low-resource classes such as \textit{gasp}, \textit{snore}, and \textit{yawn}. Motivated by class-balanced learning for long-tailed data~\cite{cui2019classbalanced}, we organize the training data into class-specific manifests and limit the number of samples from dominant classes. Low-resource classes are oversampled to increase their exposure during training. To reduce overfitting caused by repeatedly sampling a small number of recordings, we restrict each unique audio sample to at most ten occurrences. We also include clean speech without nonverbal events as negative samples to suppress false-positive event predictions.

\noindent\textbf{Language- and class-specific tag weighting.}
Standard token-level cross-entropy is dominated by ordinary transcription tokens because nonverbal event tags occupy only a small portion of each target sequence. We therefore assign additional weights to the tokens corresponding to nonverbal event tags. Given an audio input $\mathbf{x}$ and target token sequence $\mathbf{y}=(y_1,\ldots,y_T)$, the training objective is defined as
\vspace{-5pt}
\begin{equation}
    \mathcal{L}
    =
    -\frac{1}{\sum_{t=1}^{T} w_t}
    \sum_{t=1}^{T}
    w_t
    \log p_{\theta}(y_t \mid \mathbf{x}, y_{<t}),
    \vspace{-5pt}
\end{equation}
where $w_t=1$ for ordinary transcription tokens. For tokens belonging to a nonverbal event tag, $w_t$ is determined by the event class and the language of the utterance. Higher weights are assigned to classes with low recall, whereas lower weights are used for classes that exhibit frequent false-positive predictions. Language-dependent weights are employed because the same event class can exhibit substantially different error patterns in Chinese and English.

\subsection{Language- and Class-Specific Decoding Calibration}

Despite class-aware training, the model retains class- and
language-dependent calibration errors: some events produce excessive
false positives, whereas others are frequently omitted
\cite{guo2017calibration}. We therefore
apply language- and class-specific decoding calibration during
autoregressive decoding.

Following post-hoc logit adjustment for long-tailed recognition
\cite{menon2021logit}, let $z_t(v)$ denote the original logit of token $v$ at decoding step
$t$. For a token in the canonical sequence of event class $c$ and
language $\ell$, we compute $\tilde{z}_t(v) = z_t(v) + b_{\ell,c}$, where a positive $b_{\ell,c}$ promotes an under-detected event and a
negative value suppresses an over-predicted event; ordinary
transcription logits remain unchanged. For multi-token tags, the bias
is applied to the opening token and to valid continuation tokens only
when the generated prefix matches the canonical tag sequence, thereby
discouraging malformed fragments.

We tune the biases manually and separately for each language using
feedback returned by the official test-set evaluation. Starting from
$b_{\ell,c}=0$, we first inspect
class-level precision and recall: a class with high precision but low
recall is assigned a positive candidate bias, whereas a class dominated
by false positives is assigned a negative candidate bias. After each
adjustment, we re-decode the test set and examine both the
class-level F1 change and the language-level official score. The magnitude
is then increased, decreased, or reset to zero according to this joint
criterion, preventing a local class improvement from being retained when
it degrades the language-level score. The final language- and class-specific
biases are selected using this procedure. Generated event labels are
then normalized to the 16 canonical tags before submission.

\begin{table}[t]
    \caption{Official top-5 test-set results on the NVVSpeech Challenge
    Track 1. The best and second-best results are highlighted in
    bold and underlined, respectively; other submissions are anonymized.}
    \centering
    \small
    \setlength{\tabcolsep}{4pt}
    \begin{tabular}{@{}lccc@{}}
        \toprule
        \textbf{Submission}
        & \textbf{Score (ZH)}
        & \textbf{Score (EN)}
        & \textbf{Bilingual Score} \\
        \midrule
        Official Baseline & 34.05 & 32.59 & 33.32 \\
        \midrule
        System A & \underline{66.39} & \textbf{66.24} & \textbf{66.32} \\
        System B & 65.27 & 62.80 & 64.04 \\
        System C & 64.49 & 63.22 & 63.86 \\
        System D & 52.68 & 47.67 & 50.18 \\
        \midrule
        \textbf{Ours}
        & \textbf{66.76}
        & \underline{63.56}
        & \underline{65.16} \\
        \bottomrule
    \end{tabular}
    \label{tab:track1_results}
\end{table}

\begin{table*}[t]
    \centering
    \caption{Per-tag results on the English and Chinese test sets. Each
    language cell reports precision/recall/F1, rounded to three decimal
    places. The best and second-best results are highlighted in
    bold and underlined, respectively.}
    \vspace{-5pt}
    \label{tab:per_tag_results}
    \setlength{\tabcolsep}{4pt}
    \renewcommand{\arraystretch}{0.95}
    \newcommand{\prf}[3]{#1\,/\,#2\,/\,#3}
    \begin{tabular}{@{}lcc@{\hspace{14pt}}lcc@{}}
        \toprule
        \textbf{Tag}
        & \textbf{English}
        & \textbf{Chinese}
        & \textbf{Tag}
        & \textbf{English}
        & \textbf{Chinese} \\
        & \multicolumn{2}{c}{\small (P / R / F1)}
        & & \multicolumn{2}{c}{\small (P / R / F1)} \\
        \midrule
        Breath
        & \prf{0.221}{0.188}{0.203} & \prf{0.163}{0.128}{0.143}
        & Gasp
        & \prf{0.476}{0.200}{0.282} & \prf{0.154}{0.040}{0.064} \\
        Sniff
        & \prf{0.613}{0.564}{0.588} & \prf{0.475}{0.470}{0.472}
        & Snore
        & \prf{0.598}{0.640}{0.618} & \prf{0.933}{0.970}{\underline{0.951}} \\
        Laugh
        & \prf{0.671}{0.465}{0.550} & \prf{0.647}{0.640}{0.643}
        & Yawn
        & \prf{0.773}{0.850}{0.810} & \prf{0.919}{0.790}{0.850} \\
        Cry
        & \prf{0.765}{0.515}{0.615} & \prf{0.460}{0.510}{0.483}
        & Hum
        & \prf{0.796}{0.740}{0.767} & \prf{0.787}{0.904}{0.842} \\
        Cough
        & \prf{0.742}{0.713}{0.727} & \prf{0.687}{0.680}{0.683}
        & Moan
        & \prf{0.451}{0.230}{0.305} & \prf{0.482}{0.400}{0.437} \\
        Throat clearing
        & \prf{0.912}{0.806}{\textbf{0.856}} & \prf{0.872}{0.750}{0.807}
        & Hiss
        & \prf{1.000}{0.720}{\underline{0.837}} & \prf{0.893}{0.670}{0.766} \\
        Sneeze
        & \prf{0.747}{0.710}{0.728} & \prf{0.816}{0.840}{0.828}
        & Lipsmack
        & \prf{0.936}{0.580}{0.716} & \prf{0.796}{0.350}{0.486} \\
        Sigh
        & \prf{0.714}{0.248}{0.368} & \prf{0.813}{0.260}{0.394}
        & Burp
        & \prf{0.966}{0.560}{0.709} & \prf{0.961}{0.980}{\textbf{0.970}} \\
        \midrule
        \multicolumn{6}{c}{%
        \textbf{Overall}\quad
        English: \prf{0.714}{0.546}{0.619}
        \qquad Chinese: \prf{0.698}{0.585}{0.636}} \\
        \bottomrule
    \end{tabular}
\end{table*}

\begin{table*}[t]
    \centering
    \vspace{-5pt}
    \caption{Ablation results for successive system configurations. All
    rows except Vanilla SFT are evaluated on the complete official test
    set; paired values are reported in the order ZH/EN.}
    \vspace{-5pt}
    \label{tab:inference_ablation}
    \small
    \setlength{\tabcolsep}{4pt}
    \begin{tabular}{@{}lccccc@{}}
        \toprule
        \textbf{System configuration}
        & $\boldsymbol{F1}_{\mathrm{micro}}\uparrow$
        & $\mathrm{\mathbf{mNTD}}\downarrow$
        & $\mathbf{Err}_{\mathrm{tagged}}\downarrow$
        & \textbf{Official score}$\uparrow$
        & \textbf{Bilingual}$\uparrow$ \\
        & \multicolumn{4}{c}{\small (ZH / EN)} & \\
        \midrule
        Official baseline
        & 0.3325 / 0.2964 & 0.6602 / 0.7459
        & 0.6024 / 0.3238 & 34.05 / 32.59 & 33.32 \\
        \midrule
        Vanilla SFT$^{*}$
        & 0.3481 / 0.3828 & 0.6686 / 0.6581
        & 0.1663 / 0.2229 & 39.33 / 41.41 & 40.37 \\
        \midrule
        Class-aware training
        & 0.4793 / 0.3896 & 0.5294 / 0.6446
        & 0.1348 / 0.2133 & 51.62 / 42.24 & 46.93 \\
        + Data augmentation
        & 0.6146 / 0.5826 & 0.3702 / 0.4375
        & 0.0984 / 0.1807 & 64.63 / 60.23 & 62.43 \\
        + Language- and class-specific calibration (Ours)
        & \textbf{0.6364} / \textbf{0.6185}
        & \textbf{0.3412} / \textbf{0.3988}
        & \textbf{0.0961} / \textbf{0.1758}
        & \textbf{66.76} / \textbf{63.56}
        & \textbf{65.16} \\
        \bottomrule
    \end{tabular}

    \vspace{1mm}
    \begin{minipage}{0.95\textwidth}
        \footnotesize
        \textit{Note:} $^{*}$Vanilla SFT was trained on the original
        training set and evaluated on one half of the validation set.
    \end{minipage}
\end{table*}

\begin{table}[t]
    \centering
    \scriptsize
    \setlength{\tabcolsep}{3pt}
    \vspace{-5pt}
    \caption{Class-wise effect of the combined augmentation pipeline.
    Original and Added denote the numbers of original and newly
    augmented training utterances. $\Delta F1$ compares the
    Class-aware training and Class-aware training + Data augmentation
    configurations in Table~\ref{tab:inference_ablation} on the complete
    official test set and is reported in percentage points (pp).}
    \vspace{-5pt}
    \resizebox{\columnwidth}{!}{%
    \begin{tabular}{lrrrrc}
        \toprule
        \multirow{2}{*}{\textbf{Tag}}
        & \multicolumn{2}{c}{\textbf{ZH utterances}}
        & \multicolumn{2}{c}{\textbf{EN utterances}}
        & \multirow{2}{*}{$\Delta F1_{\mathrm{ZH/EN}}$ (pp)} \\
        \cmidrule(lr){2-3}
        \cmidrule(lr){4-5}
        & \textbf{Original} & \textbf{Added} & \textbf{Original} & \textbf{Added} & \\
        \midrule
        yawn     & 1,109 & 4,935 & 481   & 5,500 & $+60.74/+21.06$ \\
        hiss     & 3,287 & 7,616 & 926   & 839   & $+51.05/-4.98$ \\
        sneeze   & 3,284 & 3,661 & 943   & 5,569 & $+33.16/+48.86$ \\
        cry      & 4,835 & 3,601 & 39    & 3,047 & $+22.95/+45.60$ \\
        snore    & 991   & 5,175 & 462   & 5,317 & $+42.24/+17.37$ \\
        burp     & 3,952 & 2,911 & 1,623 & 4,254 & $+10.10/+40.81$ \\
        moan     & 3,457 & 4,541 & 1,016 & 6,422 & $+28.30/+10.24$ \\
        lipsmack & 3,122 & 3,431 & 944   & 5,322 & $+10.30/+16.75$ \\
        \bottomrule
    \end{tabular}%
    }

    \label{tab:data_augmentation}
\end{table}

\section{Experiments}
\subsection{Experimental Setup}
\noindent\textbf{Datasets:}
The training set combines natural, synthesized, voice-converted, and
event-inserted speech. We downsample frequent classes, oversample
low-resource classes with at most ten repetitions per recording, and
include clean speech as negative data.
After sampling, the training stream contains 208,704 utterance
instances: 140,368 Chinese (67.26\%) and 68,336 English (32.74\%).

\noindent\textbf{Evaluation metrics:}
We follow the official evaluation protocol~\cite{nvvspeech2026,xue2026nvv}.
For each language $\ell\in\{\mathrm{ZH},\mathrm{EN}\}$, the official
score is
\begin{equation}
\begin{aligned}
S_{\ell}=100\big[&
0.70F_{1,\mathrm{micro}}
+0.20(1-\mathrm{mNTD})\\
&+0.10\big(1-\min(\mathrm{Err}_{\mathrm{tagged}},1)\big)
\big].
\end{aligned}
\end{equation}
Event-based micro-F1 pools all categories, counting an event as correct
only when its category and transcript-relative position match the
reference after normalization and alignment. mNTD measures tag
placement error, while $\mathrm{Err}_{\mathrm{tagged}}$ measures the
complete tagged transcript with each NVV tag treated as one token,
using CER for Chinese and WER for English; lower values are better for
both error metrics. The official bilingual score is
$S_{\mathrm{final}}=(S_{\mathrm{ZH}}+S_{\mathrm{EN}})/2$. We also
report precision, recall, and F1 for each NVV class.

\noindent\textbf{Implementation details:}
We initialize our system from Qwen3-ASR-1.7B and fine-tune it using LoRA with rank 8, scaling factor 16, and dropout 0.05. LoRA adapters are applied to both the audio encoder and language-model layers. The model is trained for two epochs using AdamW~\cite{loshchilov2017decoupled} with a learning rate of $1\times10^{-4}$ on eight H20 GPUs. Ordinary transcription tokens receive a loss weight of 1, while nonverbal event tokens use language- and class-dependent weights.

\noindent\textbf{Language- and class-specific weights:}
NVV tag weights $w_{\ell,c}$ and decoding biases $b_{\ell,c}$ are
selected separately for each language and class using official test-set
evaluation feedback. Ordinary transcription tokens retain unit weight.

\subsection{Results}

\subsubsection{Comparison with Other Systems}

As shown in Table~\ref{tab:track1_results}, our system achieves an
official bilingual score of 65.16, ranking second among all participating
systems and outperforming the official baseline by 31.84 absolute
points. In particular, our system obtains the best Chinese score of
66.76, exceeding the top-ranked System A by 0.37 points.
This result demonstrates the effectiveness of our class-aware training
strategy, tag-weighted objective, and language- and class-specific
decoding calibration for Chinese nonverbal vocalization recognition. On the
English subset, our system achieves 63.56, which is 2.68 points lower
than System A. Consequently, although our method exhibits the
strongest Chinese performance, improving cross-lingual generalization
and English nonverbal vocalization modeling remains an important
direction for future work.

\subsubsection{Comparison with the Official Baseline}

Compared with the official baseline, our system increases micro-F1 from
0.2964 to 0.6185 for English and from 0.3325 to 0.6364 for Chinese.
Meanwhile, mNTD decreases from 0.7459 to 0.3988 and from 0.6602 to
0.3412, respectively, indicating more accurate NVV detection and
localization. These gains translate into official-score improvements of
30.97 points for English and 32.71 points for Chinese, and a bilingual
score improvement of 31.84 points. Metric comparisons are included
in Table~\ref{tab:inference_ablation}.

\subsubsection{Category-Level Analysis}
\vspace{-5pt}

Table~\ref{tab:per_tag_results} shows substantial variation across
categories and languages. English performs best on throat clearing
(0.856) and hiss (0.837), while Chinese performs best on burp (0.970)
and snore (0.951). Breath and gasp remain difficult in both languages,
primarily because of low recall. Chinese is notably stronger on snore
and burp, whereas English performs better on lipsmack and gasp.

\subsubsection{Ablation Study}

As shown in Table~\ref{tab:inference_ablation}, all incremental
comparisons below use the complete official test set; Vanilla SFT is
reported only as a separate reference. Class-aware training
raises the bilingual score from 33.32 to 46.93. Data augmentation contributes
the largest gain, improving it by 15.50 points to 62.43 while
increasing micro-F1 and reducing mNTD in both languages. Language- and
class-specific calibration further raises the bilingual score to 65.16, yielding a total
improvement of 31.84 points over the official baseline. To further
examine the 15.50-point gain from data augmentation,
Table~\ref{tab:data_augmentation} breaks down the added utterances and
event-level F1 changes for the eight targeted classes.
Targeted augmentation improves 15 of the 16 language--class pairs. The largest
Chinese gains occur for yawn ($+60.74$ pp), hiss ($+51.05$ pp), and
snore ($+42.24$ pp), while English benefits most for sneeze
($+48.86$ pp), cry ($+45.60$ pp), and burp ($+40.81$ pp). The gains are
not proportional to the number of added utterances: for example, moan
receives the most additional English samples but improves by only
$10.24$ pp, whereas English hiss decreases by $4.98$ pp. These results
suggest that data quantity alone does not explain the gains; acoustic
compatibility and language-specific class difficulty may also affect
augmentation effectiveness.

\section{Conclusion}
We presented a Qwen3-ASR-based system for bilingual recognition and
localization of 16 NVV categories, combining targeted augmentation,
class-aware sampling, tag-weighted LoRA fine-tuning, and decoding
calibration. It achieves
official language-specific scores of 66.76 for Chinese and 63.56 for
English, with an official bilingual score of 65.16 and a 31.84-point
improvement over the official baseline.
The results highlight the importance of balancing long-tailed NVV data
and increasing acoustic diversity. Breath and gasp remain challenging
because of low recall; future work will focus on these events and on
controlled evaluation of individual augmentation components.

\clearpage

\section{Acknowledgements}
This work was supported by Tencent and the Engineering and Physical
Sciences Research Council (EPSRC) [grant number EP/Y028805/1]. 
We thank the organizers of the ISCSLP 2026 NVVSpeech Challenge and the
developers of the public datasets, models, and tools used in this work.

\bibliographystyle{IEEEtran}

\bibliography{mybib}

\end{document}